\pdfoutput=1
\documentclass[conference]{IEEEtran}
\usepackage{cite}
\usepackage{amsmath,amssymb}
\usepackage{graphicx}
\usepackage{textcomp}
\usepackage{xcolor}
\usepackage{booktabs}
\usepackage{array}
\usepackage{tabularx}
\usepackage{multirow}
\usepackage[hidelinks]{hyperref}
\usepackage{xurl}

\newcolumntype{Y}{>{\raggedright\arraybackslash}X}
\newcommand{\Done}{D\textsubscript{1}}
\newcommand{\Hreal}{H\textsubscript{cust}}
\newcommand{\Hsyn}{H\textsubscript{syn}}
\newcommand{\gap}{$\circ$}

\begin{document}
\bstctlcite{IEEEexample:BSTcontrol}

\title{Horizontal Models, Vertical Systems:\\ A Position on Where Domain Knowledge Belongs in Enterprise Agents}

\author{\IEEEauthorblockN{Luciano Lucindo Chaves}
\IEEEauthorblockA{\textit{AI Engineering Team, Digibee}\\
São Paulo, Brazil\\
luciano.chaves@digibee.com}}

\maketitle

\begin{abstract}
Enterprises increasingly build agents for specialised domains on top of general-purpose (horizontal) models.
We argue that domain knowledge belongs in two places: tools that give the model the domain's curated patterns, validator and runtime, which make artifacts acceptable, and code that controls the flow of work, which makes acceptable artifacts cheap and fast to produce with smaller models.
We test the position on a proprietary integration-pipeline language. A frontier model run as a general agent with the domain's tools showed no detectable difference in execution-based acceptance from a scaffolded agentic builder on a mid-tier and a small model on 32 held-out cases ($-$4.7\,pp [$-$14.1; 1.6]), at 6.9 times the cost and 2.2 times the build time; at the mid-tier model's price per token the cost ratio would be 3.5.
We set this comparison beside published evidence from 2025 and 2026, including results that conflict with it, describe the components of a vertical system, discuss where the position may not hold, and state two hypotheses and a factorial design that would test them.
\end{abstract}


\section{Position}
\label{sec:position}

We use \emph{horizontal} for general-purpose models and agent platforms, built for breadth by model providers, and \emph{vertical} for systems that apply such models to a single domain.
The boundary needs an operational criterion, because a general agent can now be given domain tools, documentation and skills through protocols such as MCP.
We call a system vertical to the extent that domain knowledge is encoded in code that controls the flow of work: which model call runs, with what context, in what order, and when its result is accepted.
A general agent that receives domain tools and documentation and decides itself when to use them is horizontal; the domain knowledge is available to the model but does not constrain it.
Real systems lie between the two ends. The platform's former production builder~\cite{chaves2026sfv} is one such intermediate point: one tool-using agent writes the whole definition, and an incremental procedure with its own agent validates and repairs it.

Our position concerns agents that produce executable artifacts in a specialised enterprise domain.
Domain knowledge must be present in two places.
Knowledge exposed to the model as tools, namely curated patterns of the domain and its validator and runtime, makes artifacts acceptable; with it, a frontier general agent reaches acceptance not measurably different from that of a vertical system.
Knowledge encoded in code that controls the flow makes acceptable artifacts cheap and fast to produce, because it lets smaller models do most of the work.
We state the position as two claims.
\textbf{(C1)} A vertical system built on smaller models shows no measurable loss of acceptance against a horizontal agent built on a frontier model, at a fraction of its cost and time.
\textbf{(C2)} A frontier general agent given the same curated patterns and executable checks as a vertical system reaches acceptance not measurably different from the vertical system's, so the vertical system's control of the flow does not measurably raise acceptance; the remaining advantage of the frontier model lies in reading the specification, and a vertical system can route that work to it.
C2 does not claim that a vertical system produces more reliable artifacts: in Section~\ref{sec:anecdote} the builder passed more often on two of the three sets, but no interval excludes zero.
Section~\ref{sec:agenda} states hypotheses and a design that would test both claims.

The position is not new in kind.
Compound AI systems were proposed as the unit of progress in 2024~\cite{zaharia2024compound}; a fixed, non-agentic pipeline resolved 32.0\% of SWE-bench Lite at \$0.70 per issue, against 18.3\% at \$2.53 for SWE-agent on the same model~\cite{xia2025agentless}; simple baselines matched complex agent architectures on HumanEval at lower cost, which led to the call for cost-controlled evaluation~\cite{kapoor2025agentsthatmatter}; and practitioner guidance from Anthropic, a major model provider, recommends predefined workflows for well-defined tasks~\cite{schluntz2024effective}.
We restate the position for enterprise domains with proprietary artifact languages, where frontier models now perform well enough that the question is whether the system around them still matters, and we add one comparison from our own work and the published evidence of 2025 and 2026.

\section{A Comparison from Integration Pipelines}
\label{sec:anecdote}

Digibee is an integration platform (iPaaS) whose pipelines are written in a proprietary JSON-based domain-specific language (DSL): tracks of steps, each a connector instance with parameters, and an expression language that references the message, earlier steps and global variables.
Being proprietary, the language is scarce in training data, a setting in which current models struggle~\cite{joel2026survey}.
The \emph{scaffolded builder} described in~\cite{chaves2026sfv} generates a pipeline from a requirements specification and a workflow design.
A mid-tier model (Claude Sonnet~5.5) plans the control-flow skeleton, deterministic normalisers fix its structure, a small model (Claude Haiku~5.5) fills each step in data-dependency order, and the platform validator and a mocked execution in the real engine drive a correction loop.
In two campaigns three weeks apart it cost 49.3\% and 74.2\% less than the production builder of Section~\ref{sec:position}, and the acceptance of the two converged~\cite{chaves2026sfv}.

\textbf{Setup.} We ran Claude Opus~5.5 as a general agent through the Claude Agent SDK, which provides context compaction, subagents and file editing.
It received the same input document as the builder (specification and workflow design), the connector documentation as files, and the platform's internal MCP tools, which the platform's own agents use: connector catalogue and schemas, functions, the validator, the engine test, and the building blocks and integration archetypes that our team curated over months, the same patterns the builder receives.
The agent fetched building blocks in 46 of its 53 runs (median three in those runs) and archetypes in 36.
Some tool descriptions carry guidance from our team, for example to consult the patterns first.
It had up to 80 turns and none of the builder's planner, normalisers, data-flow analysis or definition of done.
We ran it once per case on the 21 cases of the builder's main development set (\Done) on 1~November 2026, an informal run described in~\cite{chaves2026blog}, and on 18~November on the two held-out sets of~\cite{chaves2026sfv}: 18 customer cases (\Hreal) and 14 synthetic ones (\Hsyn), which neither system had been tuned on.
The builder's artifacts are those of~\cite{chaves2026sfv}: three runs per case on \Done{} (late October) and four on each held-out set (mid-November).

\textbf{Instruments.} The same instruments were applied to both systems.
A run passes under the acceptance criterion of~\cite{chaves2026sfv}: its definition is valid and executes without an exception in the builder's test harness, which enumerates a happy path and mocks external systems.
During generation the general agent validated and tested its own pipeline and corrected it (median five test calls and one correction cycle per case); for the measurement, the definitions it delivered were executed three times in the builder's harness, with the majority deciding and no further changes.
One \Done{} case is excluded from the pass rate because the test environment lacks a shared sub-pipeline that its pipeline calls.
An LLM judge (GPT-5.2, three samples per artifact) scored both systems on the rubric of~\cite{chaves2026sfv}.
Cost comes from token counts at list price; the builder's held-out cost is estimated from token counts as in~\cite{chaves2026sfv}.
Differences are general agent minus builder, paired by case, with 95\% intervals from a two-stage bootstrap.

\begin{table}[t]
\caption{General agent (Opus 5.5) vs.\ scaffolded builder (Sonnet and Haiku 5.5). Per-case means; general agent: one run per case. Cost is relative to the scaffolded builder in each set.}
\label{tab:anecdote}
\centering
\setlength{\tabcolsep}{4pt}
\begin{tabular}{@{}llrrrr@{}}
\toprule
Set & System & Pass & Judge & Cost & Time \\
 & & (\%) & (0--1) & (rel.) & (min) \\
\midrule
\Done{} (21) & general & 85.0 & 0.75 & 6.64 & 16.4 \\
 & scaffolded & 98.4 & 0.69 & 1.00 & 5.8 \\
\Hreal{} (18) & general & 88.9 & 0.72 & 6.47 & 18.1 \\
 & scaffolded & 97.2 & 0.65 & 1.00$^e$ & 8.2 \\
\Hsyn{} (14) & general & 100.0 & 0.78 & 8.11 & 9.6 \\
 & scaffolded & 100.0 & 0.73 & 1.00$^e$ & 4.7 \\
\midrule
\multicolumn{6}{@{}l}{\emph{Held-out sets together (32 cases), general minus scaffolded (95\% CI)}} \\
\multicolumn{3}{@{}l}{Pass} & \multicolumn{3}{l}{$-$4.7\,pp [$-$14.1; 1.6]} \\
\multicolumn{3}{@{}l}{Judge score} & \multicolumn{3}{l}{+0.069 [0.039; 0.099]} \\
\multicolumn{3}{@{}l}{Cost per case} & \multicolumn{3}{l}{$\times$6.90 [6.23; 7.60]} \\
\multicolumn{3}{@{}l}{Build time} & \multicolumn{3}{l}{$\times$2.16 [1.93; 2.39]} \\
\bottomrule
\multicolumn{6}{@{}l}{$^e$Builder cost estimated from token counts.}
\end{tabular}
\end{table}

\textbf{Results.} Table~\ref{tab:anecdote} gives the outcome.
No set shows a difference in pass rate with an interval that excludes zero: on \Done{} the difference is $-$13.3\,pp [$-$30.0; 1.7], and on the held-out sets $-$4.7\,pp [$-$14.1; 1.6].
On \Done{} the general agent produced two invalid definitions and one pipeline that failed in execution; on the held-out sets all its definitions were valid, and two of its pipelines failed in execution.
Data-flow defects found by the builder's own analysis showed no detectable difference on the held-out sets (+0.09 per pipeline [$-$0.11; 0.32]).
The judge favoured the general agent in every set, by 0.05 to 0.07.

The general agent cost 6.6, 6.5 and 8.1 times as much per case on the three sets and took 2.0 to 2.8 times as long.
Its list price per token is twice that of Sonnet~5.5 in every token class, so the same token volume at Sonnet's price would still cost 3.2 to 4.1 times as much as the builder.

\textbf{Same agent, mid-tier model.} We also ran the general agent with Claude Sonnet~5.5, with the same harness, tools and limits and each model at its default effort. On the held-out sets it passed as often as with Opus (93.8\%) at 1.8 times the builder's cost and 0.85 times its time, but not with equivalent output. It fetched building blocks in 35 of 53 cases (median two in those cases), its held-out pipelines had 36\% fewer steps than the builder's, mostly data-transformation and logging steps, and in 22 of 53 cases none of its own test runs passed before it stopped. Neither the pass criterion nor the judge, which scored it 0.04 above the builder, penalised this. The curated patterns were available to the model, and the model decided how much of them to use.

\textbf{Reading.} The data are consistent with C1 and C2 and do not show that the vertical system produces more reliable artifacts.
The general agent was general only in how it controlled the flow; it used the curated patterns and called the domain's validator and engine, and that grounding is the part the two systems share.
Because the judge also preferred the smaller pipelines of the mid-tier agent, its preference is weak evidence; if a frontier model earns its price, the likely place is reading the specification and planning. In a vertical system, giving that phase alone to a frontier model is a routing decision; in the builder, the requirements and skeleton calls account for about half of the cost per case~\cite{chaves2026sfv}.

\textbf{Limitations.} The general agent ran once per case and the builder three or four times. The two systems used different models, and with the builder's mid-tier model the general agent produced smaller pipelines, so its cost cannot be compared at equal output; we did not run the builder with Opus as the planning model.
Both systems had the curated patterns and the executable checks, so the comparison does not separate their contributions to acceptance.
The builder was developed on \Done, its test harness is the instrument for both systems, in one of the four builder runs on \Hreal{} the input also listed the accounts and global variables for each step, the judge was not validated against human ratings, and the author built the vertical system.

\section{Published Evidence}
\label{sec:evidence}

Table~\ref{tab:evidence} lists studies and reports from 2025 and 2026 that bear on the position.
We searched arXiv, the ACL Anthology, IEEE and ACM software-engineering venues (ICSE with its SEIP track, ASE, ICSME, SANER, TSE) and industry publishers in November 2026 for agent benchmarks on enterprise or domain tasks, studies that vary the scaffold or the model with the other fixed, studies of small or fine-tuned models on narrow tasks, and surveys and forecasts on enterprise AI.
We kept items with a quantitative finding.
The selection is not systematic, and the direction column records our reading of each item.

\begin{table*}[t]
\caption{Published evidence from 2025--2026. Direction: + a system or specialisation effect is measured or forecast; \gap{} a gap of general agents is shown or forecast, but no remedy is tested; $\pm$ mixed; $-$ against the position.}
\label{tab:evidence}
\centering
\footnotesize
\begin{tabularx}{\textwidth}{@{}>{\raggedright\arraybackslash}p{3.3cm}>{\raggedright\arraybackslash}p{1.7cm}Yc@{}}
\toprule
Source & Kind & Finding relevant to the position & Dir. \\
\midrule
\multicolumn{4}{@{}l}{\emph{Academic}} \\
HAL, ICLR 2026~\cite{kapoor2026hal} & Leaderboard & With the model fixed, a task-specific scaffold beats a generalist one in 11 of 12 runs on SWE-bench Verified Mini (46\% vs.\ 12\% with GPT-5) and 9 of 12 on CORE-Bench Hard, but costs more in 20 of 24. & + \\
Masoumzadeh et al., 2025~\cite{masoumzadeh2025workflows} & Empirical study & 89.2\% of GPT-4o-mini workflows in a JSON workflow DSL had a defect; GPT-4o repaired 4.6\% of defects alone and 28.9\% with a static analyser's feedback. & + \\
Iyer et al., 2026~\cite{iyer2026dags} & Method & A deterministic compiler behind an intermediate representation yields 99--100\% syntactically valid JSON routing rules; judge-rated validity for one model rises from 56.4\% to 80.6\%. & + \\
Marquez Ayala et al., 2025~\cite{ayala2025slm} & Empirical study & A fine-tuned 12B model generates low-code JSON workflows about 10\% better than GPT-4o and Gemini-2.0-Flash, both given retrieval. & + \\
Meta-Harness, 2026~\cite{lee2026metaharness} & Method & With the model fixed, an optimised harness adds 7.7 points on text classification with 4 times fewer context tokens. & + \\
ToolOrchestra, 2025~\cite{su2025toolorchestra} & Method & An 8B model trained to orchestrate models and tools scores 37.1\% on Humanity's Last Exam against 35.1\% for GPT-5, 2.5 times more efficiently (general tasks). & + \\
AutoCover, ICSE-SEIP 2026~\cite{rastenis2026autocover} & Industrial study & On 9 Go subjects, a multi-agent test-generation pipeline reaches 93.2\% median coverage in 10 minutes; Cursor and Claude Code with the same rules and tools are at 0\%, and Claude Code needs 41.4 minutes to reach 95\% coverage against 10.8. & + \\
TerraFormer, ICSE-SEIP 2026~\cite{jana2026terraformer} & Method & Fine-tuning a small model with Terraform verifier feedback (syntax, deployability, policy) raises correctness by 11.7 to 19.6\% and beats models 50 times larger on two of three benchmarks. & + \\
Terminal-Bench, 2026~\cite{merrill2026terminalbench} & Benchmark & Changing the model in one harness moves success by up to 51.4 points, changing the harness by up to 16.9; model selection usually matters more than the scaffold. & $-$ \\
General Agent Evaluation, ICLR 2026 workshop~\cite{bandel2026general} & Benchmark & The architecture moves results by up to 12 points within one model, but the backbone dominates; on 4 of 6 benchmarks top general agents are indistinguishable from heavily customised domain agents. & $-$ \\
Brilliantov et al., 2026~\cite{brilliantov2026harness} & Empirical study & With the same model and time on MLE-bench, a minimal coding agent medals in 62.5\% of competitions against 47.1\% for the best of four task-specific harnesses, at 6.2 times the model cost of one. & $-$ \\
Vishwanath et al., Nat.\ Med.\ 2026~\cite{vishwanath2026clinical} & Benchmark & Frontier general models outperform two commercial clinical AI tools in all three evaluations (MedQA: 97.4\% against 89.6\% and 88.4\%); one vendor has asked for a retraction. & $-$ \\
CRMArena-Pro, 2025~\cite{huang2025crmarenapro} & Benchmark & Leading LLM agents succeed in about 58\% of single-turn and 35\% of multi-turn CRM business tasks. & \gap \\
SWE-Bench Pro, 2025~\cite{deng2025swebenchpro} & Benchmark & With 50 turns, GPT-5 resolves 41.8\% of public tasks; on 18 proprietary repositories, Claude Opus 4.1 resolves 17.8\% and GPT-5 15.7\%. & \gap \\
\midrule
\multicolumn{4}{@{}l}{\emph{Industry}} \\
MIT NANDA, 2025~\cite{challapally2025genaidivide} & Survey, interviews & 95\% of organisations report no measurable return; purchased, customised tools reached deployment about 67\% of the time against 33\% for internal builds; the report does not attribute the divide to model quality. & + \\
McKinsey, Nov.\ 2025~\cite{mckinsey2025stateofai} & Survey ($n$=1,993) & 23\% of organisations are scaling an agentic system; high performers are 2.8 times as likely to have redesigned workflows (55\% vs.\ 20\%). & + \\
Gartner, Apr.\ 2025~\cite{gartner2025slm} & Forecast & By 2027, organisations will use small task-specific models at least three times more than general-purpose LLMs. & + \\
Gartner, Oct.\ 2025~\cite{gartner2025trends} & Forecast & By 2028, over half of the generative AI models used by enterprises will be domain-specific. & + \\
Gartner, Jun.\ 2025~\cite{gartner2025canceled} & Forecast & Over 40\% of agentic AI projects will be cancelled by the end of 2027, due to cost, unclear value or inadequate risk controls. & \gap \\
Menlo Ventures, Dec.\ 2025~\cite{menlo2025enterprise} & Market data & Enterprise spending on vertical AI applications reached \$3.5B, nearly three times 2024; spending on horizontal applications was larger, at \$8.4B. & $\pm$ \\
Stanford AI Index 2025~\cite{stanford2025aiindex} & Report & The score gap between the top and tenth-ranked model fell from 11.9\% to 5.4\% in one year. & $\pm$ \\
\bottomrule
\end{tabularx}
\end{table*}

The items that measure a system effect directly are the most relevant to the position.
With the model held fixed, task-specific scaffolds outperform a generalist scaffold in most runs of the Holistic Agent Leaderboard~\cite{kapoor2026hal}, an optimised harness improves accuracy with less context~\cite{lee2026metaharness}, an industrial test-generation pipeline reaches high coverage several times faster than general coding agents given the same rules~\cite{rastenis2026autocover}, a static analyser's feedback raises defect repair in a workflow DSL about sixfold~\cite{masoumzadeh2025workflows}, and a deterministic compiler behind an intermediate representation makes JSON output syntactically valid~\cite{iyer2026dags}.
Small or specialised models match or exceed larger general ones on narrow tasks when they are fine-tuned on the domain or its verifiers~\cite{ayala2025slm,jana2026terraformer}, and a small model can orchestrate larger ones~\cite{su2025toolorchestra}.
Four items point the other way~\cite{merrill2026terminalbench,bandel2026general,brilliantov2026harness,vishwanath2026clinical}: the model matters more than the scaffold on terminal tasks and across six agent benchmarks, a minimal scaffold outperforms task-specific harnesses in ML engineering, and frontier general models outperform commercial clinical tools.
All four draw their conclusions from accuracy: Terminal-Bench draws its conclusion when optimising for performance, General Agent Evaluation reports no cost for the domain agents, and in~\cite{brilliantov2026harness} the minimal agent's model cost was 6.2 times that of one structured harness. These results bear on C2 rather than on C1.
A plausible reading is that the balance depends on the domain; terminal work, Python and medical knowledge are well represented in training data, and proprietary DSLs are not~\cite{joel2026survey}. None of these studies concerns a proprietary language with its own validator and runtime.
The benchmarks marked \gap{} show that general agents are far from dependable on enterprise tasks, but they do not test whether a vertical system closes the gap; the authors of SWE-Bench Pro attribute the drop on proprietary repositories to the difficulty of enterprise codebases~\cite{deng2025swebenchpro}.

The industry reports are surveys and forecasts, often from parties with commercial interests, and we give them less weight.
Their direction is the same: value is associated with workflow integration and domain-specific models~\cite{challapally2025genaidivide,mckinsey2025stateofai,gartner2025slm,gartner2025trends}.
Spending on horizontal applications was still larger than on vertical ones in 2025~\cite{menlo2025enterprise}, and the convergence of model scores~\cite{stanford2025aiindex} can be read either as a commoditisation of the model, which supports the position, or as evidence that general models improve quickly enough to absorb vertical work.

\section{What a Vertical System Contains}
\label{sec:contents}

The builder of Section~\ref{sec:anecdote} took more than 350 batch runs over almost ninety revisions~\cite{chaves2026blog}.
From that history we identify five components in which domain knowledge resides; each has been described before in isolation, and the companion report gives the details~\cite{chaves2026sfv}.
The first three control the flow; the last two ground the system in the domain's checks. The general agent of Section~\ref{sec:anecdote} had the validator and the engine of the fourth as tools, together with the curated patterns that the builder's planner receives.

\textbf{Deterministic enforcement.} Structural constraints of the artifact language are enforced by code after each model call. Defects that we addressed through instructions recurred or moved; the same defects handled by a normaliser did not recur.

\textbf{Scoped context in dependency order.} Each model call sees one unit of the artifact and the concrete output schemas of the units it depends on, so that data-flow references are generated against real fields.

\textbf{Model routing by subtask.} Narrow, schema-bound subtasks go to a small model and open-ended planning to a larger one. Moving the per-step fill to the small model reduced cost without a loss of pass rate we could detect; moving correction or credential assignment to it raised builder failures.

\textbf{Execution-grounded acceptance.} The domain's validator and runtime decide whether an artifact is done, after triage of the validator's own false positives; the model's assessment of its work is not used for acceptance.

\textbf{Domain measurement instruments.} The acceptance criterion, the test harness with mocks and payload probes, the validator triage and the cost accounting are software built for the domain, and they contain defects of their own; we found more than twenty~\cite{chaves2026blog}.

\section{Where the Position May Not Hold}
\label{sec:counter}

\textbf{Models keep improving.} Methods that scale with computation have repeatedly overtaken methods that encode human knowledge~\cite{sutton2019bitter}, and scaffolding built around the weaknesses of one model generation may become unnecessary in the next. In our controlled study the production builder, which relies more on the model, closed the acceptance gap within three weeks at a higher cost per case~\cite{chaves2026sfv}, and in Section~\ref{sec:anecdote} a frontier general agent showed no detectable difference from the builder in acceptance. We conjecture from these two cases that acceptance converges faster than efficiency. The components of Section~\ref{sec:contents} do not depend on a particular model, so a vertical system can adopt a better model when one appears.

\textbf{Vertical systems can be expensive to build and maintain.} The investment pays off when the domain has enough volume and when errors in its artifacts are costly; for low-volume or exploratory tasks a horizontal agent is likely the better choice.

\textbf{The evidence is uneven.} Several results compare harnesses and models at different points in time, most agent evaluations are single runs~\cite{kapoor2026hal}, the industry reports are not peer-reviewed, and four items in Table~\ref{tab:evidence} conflict with the position.

\section{Research Directions}
\label{sec:agenda}

\textbf{The system as the unit of analysis.} Agent papers and leaderboards should state the model, the scaffold, the verifier and the routing separately and vary one with the others fixed, as cost-controlled evaluation~\cite{kapoor2025agentsthatmatter} and HAL~\cite{kapoor2026hal} do for scaffolds. The position yields two testable hypotheses for a fixed domain with an executable acceptance test: \emph{(H1) the system configuration explains more of the variance in cost per case than the choice among current models; (H2) access to the domain's curated patterns and executable checks explains more of the variance in acceptance than the system configuration does.} A factorial design crosses system (horizontal agent, domain agent loop, vertical system), model (several current models in the planning role) and grounding (none, curated patterns only, validator and runtime only, both), runs each case several times, and fits a mixed-effects model with the case as a random effect. Comparing domains with high and low representation in training data, such as terminal tasks and a proprietary DSL, would test whether the domain moderates the effects.

\textbf{Open testbeds for proprietary languages.} No public benchmark exists for most domain-specific languages~\cite{joel2026survey}. Testbeds that ship a synthetic DSL together with its validator and runtime would let vertical components be compared outside the company that built them.

\textbf{Acceptance by execution, with cost.} In Section~\ref{sec:anecdote} the judge favoured the general agent in every set while execution found no detectable difference, and neither penalised the smaller pipelines of the mid-tier agent; the two instruments measure different properties, and instruments that check adherence to the domain's patterns, such as observability and error handling, are still missing. Evaluations of domain agents should apply one execution-based criterion to every system, count runs without an artifact as failures, and report cost and time per case.

\textbf{Instruments as software under test, and search with domain priors.} Measurement code for agents is written quickly and changes during a study; reporting norms should include the version of each instrument. The design space is also large: choosing among five models for each of six phases of our builder gives 15,625 configurations; with five replicas each, an exhaustive sweep on the 53 cases of Section~\ref{sec:anecdote} would take about 4.1 million builds. Harness optimisation~\cite{lee2026metaharness} and orchestration learning~\cite{su2025toolorchestra} search parts of such spaces; encoding domain knowledge as constraints on that search is open, as is the question of how much of a vertical system transfers to an adjacent domain~\cite{hassan2025agenticse}.

\section{Conclusion}

For agents that build executable artifacts in a specialised domain, we hold that domain knowledge belongs both in tools that give the model the domain's curated patterns and checks and in code that controls the flow, and that the second buys efficiency rather than acceptance.
In our comparison a frontier general agent with the domain's tools showed no detectable difference in acceptance from a vertical system on a mid-tier and a small model on 32 held-out cases, scored slightly higher with an LLM judge, and cost 6.9 times as much and took 2.2 times as long.
The published evidence of 2025 and 2026 points mostly in the same direction, with four exceptions discussed in Section~\ref{sec:evidence}.
The hypotheses above would turn the position into claims that can be refuted.

\section*{Acknowledgment}
The author acknowledges the use of Claude (Anthropic) to assist in drafting initial text from the author's notes, data and literature references. The author subsequently rewrote, verified, and refined all sections and takes full responsibility for the final content.

\bibliographystyle{IEEEtran}
\bibliography{refs}

\begin{thebibliography}{10}
\providecommand{\url}[1]{#1}
\csname url@samestyle\endcsname
\providecommand{\newblock}{\relax}
\providecommand{\bibinfo}[2]{#2}
\providecommand{\BIBentrySTDinterwordspacing}{\spaceskip=0pt\relax}
\providecommand{\BIBentryALTinterwordstretchfactor}{4}
\providecommand{\BIBentryALTinterwordspacing}{\spaceskip=\fontdimen2\font plus
\BIBentryALTinterwordstretchfactor\fontdimen3\font minus
  \fontdimen4\font\relax}
\providecommand{\BIBforeignlanguage}[2]{{%
\expandafter\ifx\csname l@#1\endcsname\relax
\typeout{** WARNING: IEEEtran.bst: No hyphenation pattern has been}%
\typeout{** loaded for the language `#1'. Using the pattern for}%
\typeout{** the default language instead.}%
\else
\language=\csname l@#1\endcsname
\fi
#2}}
\providecommand{\BIBdecl}{\relax}
\BIBdecl

\bibitem{chaves2026sfv}
L.~L. Chaves, R.~Novais, and P.~Calvache, ``Scaffold, fill, verify: An
  industrial experience report on agentic generation of integration
  pipelines,'' arXiv preprint arXiv:2611.40322, 2026.

\bibitem{zaharia2024compound}
M.~Zaharia, O.~Khattab, L.~Chen \emph{et~al.}, ``The shift from models to
  compound {AI} systems,'' BAIR Blog,
  \url{https://bair.berkeley.edu/blog/2024/02/18/compound-ai-systems/}, Feb.
  2024.

\bibitem{xia2025agentless}
C.~S. Xia, Y.~Deng, S.~Dunn, and L.~Zhang, ``Demystifying {LLM}-based software
  engineering agents,'' \emph{Proceedings of the ACM on Software Engineering},
  vol.~2, no. FSE, pp. 801--824, 2025.

\bibitem{kapoor2025agentsthatmatter}
S.~Kapoor, B.~Stroebl, Z.~S. Siegel, N.~Nadgir, and A.~Narayanan, ``{AI} agents
  that matter,'' \emph{Transactions on Machine Learning Research}, 2025.

\bibitem{schluntz2024effective}
E.~Schluntz and B.~Zhang, ``Building effective agents,'' Anthropic,
  \url{https://www.anthropic.com/research/building-effective-agents}, Dec.
  2024.

\bibitem{joel2026survey}
S.~Joel, J.~J. Wu, and F.~H. Fard, ``A survey on {LLM}-based code generation
  for low-resource and domain-specific programming languages,'' \emph{ACM
  Transactions on Software Engineering and Methodology}, vol.~35, no.~11, pp.
  1--66, Nov. 2026.

\bibitem{chaves2026blog}
L.~Chaves, ``Horizontal models, vertical systems: Why a good model is not
  enough,'' Digibee Blog,
  \url{https://www.digibee.com/blog/horizontal-models-vertical-systems-why-a-good-model-is-not-enough},
  Nov. 2026, accessed 2026-11-18.

\bibitem{kapoor2026hal}
S.~Kapoor, B.~Stroebl, P.~Kirgis \emph{et~al.}, ``Holistic agent leaderboard:
  The missing infrastructure for {AI} agent evaluation,'' in
  \emph{International Conference on Learning Representations (ICLR)}, 2026,
  arXiv:2510.11977.

\bibitem{masoumzadeh2025workflows}
S.~Masoumzadeh, K.~Gallaba, D.~Lin, and A.~E. Hassan, ``Towards reliable
  generation of executable workflows by foundation models,'' arXiv preprint
  arXiv:2509.25117v2, 2025.

\bibitem{iyer2026dags}
A.~Iyer, B.~Khetharpal, S.~Upadhya, and R.~Rajagopal, ``Generating workflow
  {DAGs} from natural language with non-reasoning {LLMs},'' arXiv preprint
  arXiv:2608.30250, 2026.

\bibitem{ayala2025slm}
O.~Marquez~Ayala, P.~Bechard, E.~Chen, M.~Baird, and J.~Chen, ``Fine-tune an
  {SLM} or prompt an {LLM}? {T}he case of generating low-code workflows,'' in
  \emph{KDD 2025 Workshop on Structured Knowledge for Large Language Models
  (SKnowLLM)}, 2025, arXiv:2505.24189.

\bibitem{lee2026metaharness}
Y.~Lee, R.~Nair, Q.~Zhang, K.~Lee, O.~Khattab, and C.~Finn, ``{Meta-Harness}:
  End-to-end optimization of model harnesses,'' arXiv preprint
  arXiv:2603.28052, 2026.

\bibitem{su2025toolorchestra}
H.~Su, S.~Diao, X.~Lu \emph{et~al.}, ``{ToolOrchestra}: Elevating intelligence
  via efficient model and tool orchestration,'' arXiv preprint
  arXiv:2511.21689, 2025.

\bibitem{rastenis2026autocover}
M.~Rastenis, B.~Chou, S.~{Roy Choudhary}, and R.~Just, ``Automated software
  test generation at industry scale using a multi-agent architecture and
  workflow integration,'' in \emph{Proc. IEEE/ACM 48th International Conference
  on Software Engineering: Software Engineering in Practice (ICSE-SEIP)}, 2026.

\bibitem{jana2026terraformer}
P.~Jana, S.~Davidson, B.~Bhasker, A.~Kan, A.~Deoras, and L.~Callot,
  ``{TerraFormer}: Automated infrastructure-as-code with {LLMs} fine-tuned via
  policy-guided verifier feedback,'' in \emph{Proc. IEEE/ACM 48th International
  Conference on Software Engineering: Software Engineering in Practice
  (ICSE-SEIP)}, 2026, arXiv:2601.08734.

\bibitem{merrill2026terminalbench}
M.~A. Merrill, A.~G. Shaw, N.~Carlini \emph{et~al.}, ``{Terminal-Bench}:
  Benchmarking agents on hard, realistic tasks in command line interfaces,''
  arXiv preprint arXiv:2601.11868, 2026.

\bibitem{bandel2026general}
E.~Bandel, A.~Yehudai, L.~Eden \emph{et~al.}, ``General agent evaluation,'' in
  \emph{ICLR 2026 Workshop on Agents in the Wild}, 2026, arXiv:2602.22953v2.

\bibitem{brilliantov2026harness}
K.~Brilliantov, A.~Hern{\'a}ndez-Cano, and E.~Abb{\'e}, ``How much of a harness
  does a strong agent need for autonomous {ML} engineering?'' arXiv preprint
  arXiv:2609.40303, 2026.

\bibitem{vishwanath2026clinical}
K.~Vishwanath, A.~Alyakin, M.~Ghosh \emph{et~al.}, ``General-purpose large
  language models outperform specialized clinical {AI} tools on medical
  benchmarks,'' \emph{Nature Medicine}, vol.~32, no.~7, pp. 2405--2409, 2026.

\bibitem{huang2025crmarenapro}
K.-H. Huang, A.~Prabhakar, O.~Thorat \emph{et~al.}, ``{CRMArena-Pro}: Holistic
  assessment of {LLM} agents across diverse business scenarios and
  interactions,'' arXiv preprint arXiv:2505.18878, 2025.

\bibitem{deng2025swebenchpro}
X.~Deng, J.~Da, E.~Pan \emph{et~al.}, ``{SWE-Bench Pro}: Can {AI} agents solve
  long-horizon software engineering tasks?'' arXiv preprint arXiv:2509.16941v2,
  Nov. 2025.

\bibitem{challapally2025genaidivide}
A.~Challapally, C.~Pease, R.~Raskar, and P.~Chari, ``The {GenAI} divide: State
  of {AI} in business 2025,'' MIT NANDA, Tech. Rep., Jul. 2025, preliminary
  findings.

\bibitem{mckinsey2025stateofai}
{McKinsey \& Company}, ``The state of {AI} in 2025: Agents, innovation, and
  transformation,'' QuantumBlack, AI by McKinsey, Tech. Rep., Nov. 2025.

\bibitem{gartner2025slm}
{Gartner}, ``Gartner predicts by 2027, organizations will use small,
  task-specific {AI} models three times more than general-purpose large
  language models,'' Press release, Apr. 2025.

\bibitem{gartner2025trends}
------, ``Gartner identifies the top strategic technology trends for 2026,''
  Press release, Oct. 2025.

\bibitem{gartner2025canceled}
------, ``Gartner predicts over 40\% of agentic {AI} projects will be canceled
  by end of 2027,'' Press release, Jun. 2025.

\bibitem{menlo2025enterprise}
{Menlo Ventures}, ``2025: The state of generative {AI} in the enterprise,''
  Report, Dec. 2025.

\bibitem{stanford2025aiindex}
{Stanford Institute for Human-Centered AI}, ``The {AI} index 2025 annual
  report,'' Stanford University, Tech. Rep., 2025.

\bibitem{sutton2019bitter}
R.~Sutton, ``The bitter lesson,''
  \url{http://www.incompleteideas.net/IncIdeas/BitterLesson.html}, Mar. 2019.

\bibitem{hassan2025agenticse}
A.~E. Hassan, H.~Li, D.~Lin \emph{et~al.}, ``Agentic software engineering:
  Foundational pillars and a research roadmap,'' arXiv preprint
  arXiv:2509.06216, 2025.

\end{thebibliography}

\end{document}